%% file: main.tex
\documentclass[10pt,letterpaper,twocolumn]{article}
\usepackage[letterpaper,textwidth=7in,textheight=9.2in,centering,footskip=26pt]{geometry}
\usepackage[T1]{fontenc}
\usepackage{tgtermes}
\usepackage{microtype}
\usepackage{graphicx,booktabs,pifont,xcolor,tabularx,array}
\usepackage{amsmath,amssymb}
\usepackage{float,algorithm,algorithmic}
\usepackage[font=small,labelfont=bf,skip=5pt]{caption}
\usepackage{enumitem}
\usepackage{titlesec}
\usepackage[numbers,sort&compress]{natbib}
\usepackage{xurl}
\definecolor{linkblue}{HTML}{174C70}
\usepackage[colorlinks=true,allcolors=linkblue,bookmarksnumbered=true]{hyperref}

\hypersetup{
  pdftitle={ToolKV: Turning Tool Waits into Scheduling Opportunities for Programmatic Tool-Calling Agents},
  pdfauthor={Haojie Lei, Yu Zhao, Xingye Pan, Boyu Liu, Zaige Fei, Junxue Zhang},
  pdfkeywords={LLM serving, KV cache, programmatic tool calling, agent systems, hybrid reload}
}

\titleformat{\section}{\large\bfseries\raggedright}{\thesection}{.6em}{}
\titleformat{\subsection}{\normalsize\bfseries\raggedright}{\thesubsection}{.65em}{}
\titleformat{\paragraph}[runin]{\normalsize\bfseries}{}{0pt}{}
\titlespacing*{\section}{0pt}{11pt plus 2pt minus 2pt}{5pt}
\titlespacing*{\subsection}{0pt}{8pt plus 2pt minus 1pt}{3pt}
\titlespacing*{\paragraph}{0pt}{5pt plus 1pt minus 1pt}{.45em}
\setlist[itemize]{leftmargin=1.4em,topsep=3pt,itemsep=2pt,parsep=0pt}
\newcommand{\sys}{ToolKV}
\newcommand{\plancast}{the residual-plan forecaster}
\newcommand{\Plancast}{The residual-plan forecaster}

\newcommand{\pos}[1]{\left[#1\right]_{+}}
\newcolumntype{Y}{>{\raggedright\arraybackslash}X}

\begin{document}
\raggedbottom
\twocolumn[{
\begin{center}
{\fontsize{18}{21}\selectfont\bfseries
ToolKV: Turning Tool Waits into Scheduling Opportunities\\
for Programmatic Tool-Calling Agents\par}
\vspace{9pt}
{\large
Haojie Lei\quad Yu Zhao\quad Xingye Pan\quad Boyu Liu\quad Zaige Fei\quad Junxue Zhang\par}
\vspace{5pt}
University of Science and Technology of China
\end{center}
\begin{center}
\begin{minipage}{0.93\textwidth}
\noindent\textbf{Abstract.}\enspace
LLM agents alternate model inference with tool execution, leaving reusable
key--value (KV) caches competing for GPU memory during long and variable
waits. Retaining these caches limits memory available to other requests,
while offloading them can delay the agent's next model turn. We present
ToolKV, a serving system for programmatic tool calling, where agents compose
tool invocations into executable programs. ToolKV uses the evolving program
to estimate when cached state will be needed and the newly appended prompt
tokens to determine how much restoration can overlap computation. It updates
arrival forecasts as tools execute and combines them with recovery and
queueing costs to manage KV placement across CPU and GPU memory. Its two-stage restoration supports partial bulk prefetch during tool
execution and layerwise transfer during suffix prefill. Implemented in vLLM and LMCache, ToolKV
reduces mean model-serving time by 34.1--47.9\% relative to Continuum
across four arrival rates.
\end{minipage}
\end{center}
\vspace{6pt}
}]

\section{Introduction}
\label{sec:intro}

Large language models are increasingly deployed as agents that plan, call
tools, inspect results, and act on the outcome \cite{react}. An agentic task
alternates model reasoning with web search, code execution, tests, and API
calls \cite{toolformer,sweagent}. Serving such tasks requires managing reusable key--value (KV) caches
across model invocations separated by tool execution.

Programmatic tool calling (PTC) is emerging as an important direction for
agent systems, with support in Claude and DeepSeek Harness
\cite{anthropic2025ptc,deepseek2026harness}. PTC shifts tool orchestration
from individual model-issued calls to executable programs that combine
dependencies, parallel execution, and local result processing. By handling
multiple tool operations within one program and returning selected results,
it reduces model round trips and intermediate context growth. As agent
workflows become more complex, these efficiencies motivate broader use of
PTC and serving systems that account for program-level tool execution \cite{parrot,agentix}.

During tool execution, an agent's KV cache occupies GPU high-bandwidth
memory (HBM) without being accessed, limiting the memory available to other
requests. Serving must decide whether to retain this cache in HBM or offload
it to CPU memory based on when it will be reused. The relevant timescales
vary widely: our traces contain 4,631 tool windows from 84 complete tasks,
with a median duration of 0.325\,s and a maximum of 603.1\,s. Existing
policies use tool metadata, historical durations, or elapsed time to estimate
the remaining wait, then use these estimates to guide cache retention and
offloading \cite{continuum,cachewise,infercept,tokencake}. However, these
tool-level timing signals do not describe which operations and dependencies
remain inside an executing PTC program. Underestimating the wait can
retain idle KV in scarce HBM, leaving ready requests to queue for memory.
Overestimating it can offload or evict a prefix just before reuse, adding
transfer or recomputation to the continuation's critical path. These
mistakes turn timing errors into contention and delays across agents.

Our key observation is that the unfinished portion of a tool program
provides an evolving basis for predicting when an agent will resume model
execution. Completed operations and resolved branches update the remaining
work, allowing us to recompose the return-time distribution from the
unfinished dependencies. On 304 paired windows from 43 tasks, the first
runtime PTC update lowers median absolute arrival error from 0.608\,s to
0.053\,s. These updates create opportunities to revise cache placement
throughout tool execution. The next request's uncached tokens, or
\emph{prompt suffix}, supply a complementary signal: their prefill
computation can overlap KV restoration. PTC reveals part of this suffix
before the program returns, through the tool-call text and completed
subtool outputs selected for the next prompt. Together, these signals
identify when cached state will be reused and how much of its restoration
can overlap computation.

We present ToolKV, a serving system that connects these observations in one
cache-management loop. During tool execution, ToolKV uses updated arrival
forecasts to rank CPU/GPU cache placement plans by their recovery, migration,
and queueing costs. For offloaded state, the return forecast schedules partial Bulk prefetch;
the suffix compute window determines how much KV to leave for Layerwise
restoration after return. Placement accounts for when cached state will be
reused; restoration exploits both tool execution and suffix computation.

We implement ToolKV in vLLM and LMCache and evaluate it with Qwen3-32B on an
H200 GPU. Across four arrival rates, ToolKV reduces mean model-serving time by
34.06--47.87\% relative to Continuum.

We make three contributions:
\begin{itemize}
\item \textbf{Residual-program forecasting.} We compose unfinished tool
execution into an arrival distribution that updates with program progress.
The component can augment cache policies driven by tool-return estimates,
as demonstrated by its integration into TokenCake.

\item \textbf{Continuation-aware cache scheduling.} We turn residual program
forecasts into cost-ranked CPU/HBM placement plans, selecting physically
feasible transitions that preserve complete-prefix identity.

\item \textbf{Suffix-aware hybrid restoration.} We divide restoration between
Bulk prefetch during tool execution and Layerwise loading during suffix
prefill, using one CPU representation for both transfer paths.
\end{itemize}

\section{Background and Motivation}
\label{sec:background}

\subsection{KV Cache Management for Tool-Calling Agents}
An LLM agent alternates model inference with external tool execution. The KV
cache produced by one model request can be reused by the next request, which
typically extends the conversation with tool results. During the intervening
wait, this cache remains useful but occupies GPU memory without being accessed
by the agent.

The serving system must balance reuse latency against memory capacity \cite{pensieve}.
Retaining KV in HBM avoids a later restore, but leaves less space for other
requests. Offloading KV to CPU releases HBM while preserving the cached
computation, at the cost of data transfers \cite{mooncake,neo}. The benefit depends on the time
until the agent resumes and the demand for memory from other requests.

Offloaded KV can return in two phases. During tool execution, Bulk
prefetch uses the remaining wait to hide transfers. After tool return,
the newly appended prompt tokens require prefill computation that can
overlap Layerwise restoration. The suffix's compute window determines
how much KV can remain on CPU until return. Partial prefetch combines
these opportunities while reducing the amount of HBM occupied in advance.

\subsection{PTC Exposes a Residual Execution Plan}
\begin{figure*}[t]
\centering
\includegraphics[width=0.96\textwidth]{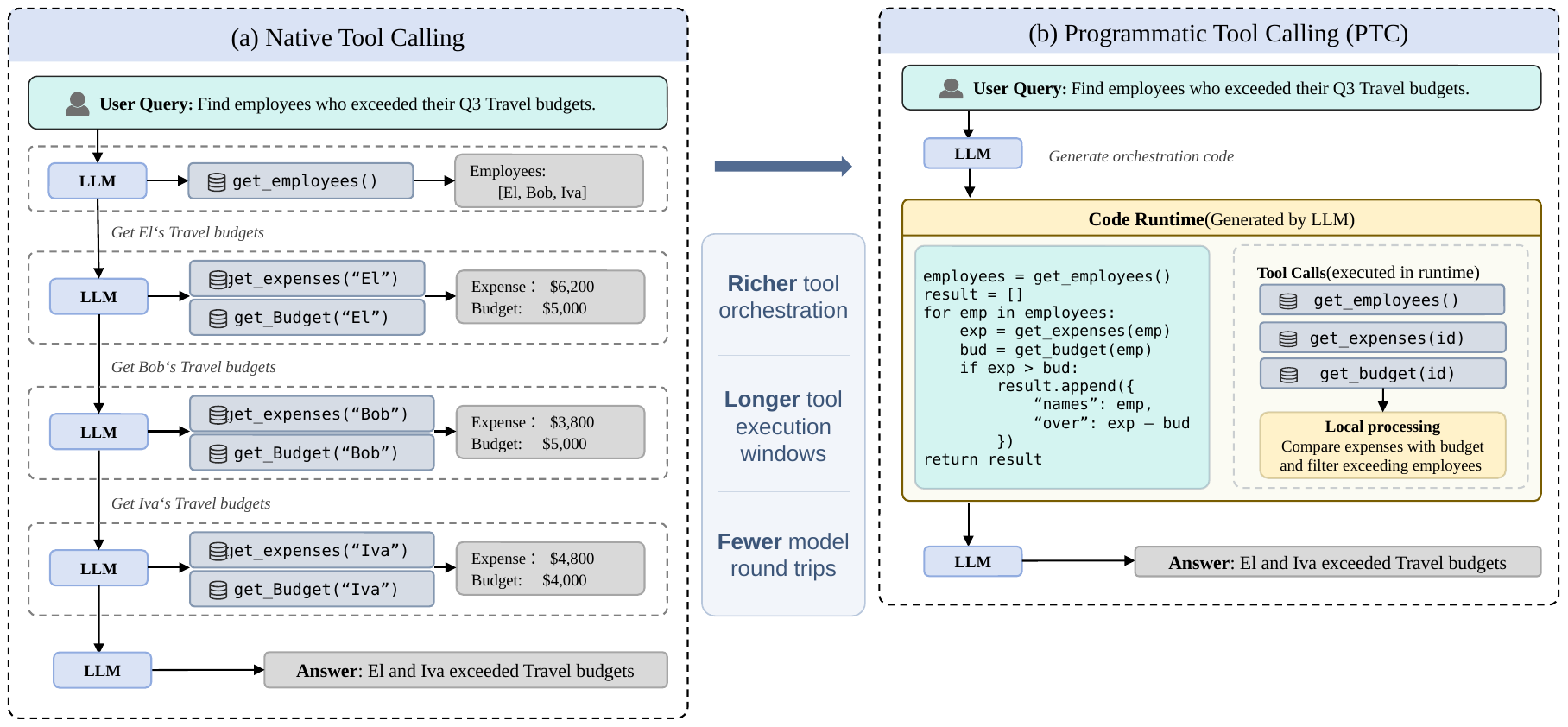}
\caption{Native tool calling (a) versus programmatic tool calling (b).
PTC moves tool orchestration and intermediate processing into a code runtime,
reducing model round trips in this travel-budget example.}
\label{fig:native-ptc}
\end{figure*}

Programmatic tool calling (PTC) lets an agent express multiple tool operations
as a program with dependencies, parallel execution, and local result
processing. Figure~\ref{fig:native-ptc} contrasts this model with issuing one
tool call per model turn. As the program executes, completed operations and
branch outcomes reveal the work that remains before control returns to the
model.

Let $G_t$ be the residual execution graph of a running PTC program at
time $t$. It contains unfinished subtool calls and local processing,
their dependencies, resolved branch choices, and concurrency constraints.
Subtool completions remove finished nodes, while branch outcomes select
the remaining execution paths. ToolKV updates $G_t$ on these program
events and recomposes the next-request forecast:
\begin{equation}
  \begin{aligned}
    R_t &= T_{\mathrm{next\ request}} - t,\\
    F_t(r)&=\Pr(R_t\le r\mid G_t),
  \end{aligned}
  \label{eq:arrival}
\end{equation}
The forecaster combines operation-duration estimates along the remaining
dependency chains and across parallel branches, respecting worker limits.
Each update therefore reflects the program structure still separating
the agent from its next model request. Section~\ref{sec:plancast} develops
this residual composition.

PTC also reveals the next prompt incrementally. The tool-call text is
known when execution begins, and subtools can produce results while other
parts of the parent program are still running. The uncached tool-call
tokens and subtool outputs already selected for the next prompt establish
a lower bound on its suffix length. As more selected output becomes
available, this bound grows and exposes additional prefill computation
that can overlap restoration. The rendered prompt supplies the exact
suffix when the program returns.

These observations define two complementary decisions. While other jobs
wait in tools, an arriving request may need memory that their cached
prefixes occupy. Their return distributions inform placement and the timing of Bulk
prefetch. The growing suffix bound supplies a compute window for choosing
how much restoration to defer until after return. On arrival, the actual prompt and
completed cache transfers determine the remaining restoration work.

\subsection{Comparison with Prior Work}
\label{sec:signals}
\begin{table}[t]
\centering
\caption{ToolKV comparison with representative baselines.}
\label{tab:signals}
\footnotesize
\setlength{\tabcolsep}{2pt}
\renewcommand{\arraystretch}{1.10}
\begin{tabularx}{\columnwidth}{@{}l*{4}{>{\centering\arraybackslash}X}@{}}
\toprule
\textbf{System} & \shortstack{Residual\\program\\forecast} &
\shortstack{Recovery\\cost} & \shortstack{Queueing\\cost} &
\shortstack{Suffix-\\adaptive\\split} \\
\midrule
InferCept & \textcolor{red!80!black}{\ding{55}} & \textcolor{green!65!black}{\ding{51}} & \textcolor{red!80!black}{\ding{55}} & \textcolor{red!80!black}{\ding{55}} \\
Continuum & \textcolor{red!80!black}{\ding{55}} & \textcolor{green!65!black}{\ding{51}} & \textcolor{green!65!black}{\ding{51}} & \textcolor{red!80!black}{\ding{55}} \\
CacheWise & \textcolor{red!80!black}{\ding{55}} & \textcolor{red!80!black}{\ding{55}} & \textcolor{red!80!black}{\ding{55}} & \textcolor{red!80!black}{\ding{55}} \\
TokenCake & \textcolor{red!80!black}{\ding{55}} & \textcolor{green!65!black}{\ding{51}} & \textcolor{red!80!black}{\ding{55}} & \textcolor{red!80!black}{\ding{55}} \\
\textbf{ToolKV (ours)} & \textcolor{green!65!black}{\ding{51}} & \textcolor{green!65!black}{\ding{51}} & \textcolor{green!65!black}{\ding{51}} & \textcolor{green!65!black}{\ding{51}} \\
\bottomrule
\end{tabularx}
\end{table}

Table~\ref{tab:signals} compares prediction, placement, and restoration
capabilities. InferCept and CacheWise update timing estimates from elapsed
time \cite{infercept,cachewise}, while Continuum explicitly models recovery
and queueing costs \cite{continuum}. TokenCake combines function-duration
estimates and workflow priorities with opportunistic offload and predictive
upload \cite{tokencake}. Its queued-request fit and priority rules differ
from explicitly modeling future queueing delay in a placement objective.
KVFlow and CacheScout use workflow structure or learned transitions to
prepare upcoming agent prefixes \cite{kvflow,cachescout}.

ToolKV exposes the work remaining \emph{inside} a PTC invocation to the cache
controller. Internal completions and branch outcomes revise the arrival
distribution by recomposing unfinished dependencies. The controller uses
this distribution to evaluate placement plans and time partial prefetch.
The suffix adds a distinct planning signal: output already selected
during PTC execution bounds the continuation's prefill work before return.
InferCept and Pie already overlap layerwise transfers with computation
\cite{infercept,pie_memory}. ToolKV connects this overlap opportunity to
prefetch planning, using the growing suffix to divide the missing prefix
between pre-return Bulk and post-return Layerwise loading.

\sys{} builds on three capabilities: (1) reconstruct the predicted
continuation from the unfinished execution graph as events arrive;
(2) use that forecast to rank feasible physical cache actions, with
real CPU/HBM commitments and foreground reservations; (3) use tool-return timing and suffix computation to divide restoration
across the two phases.
Sections~\ref{sec:plancast}--\ref{sec:splitreload} develop one
\mbox{forecast-to-execution} loop around these capabilities.

\begin{figure*}[t]
\centering
\includegraphics[width=0.98\textwidth]{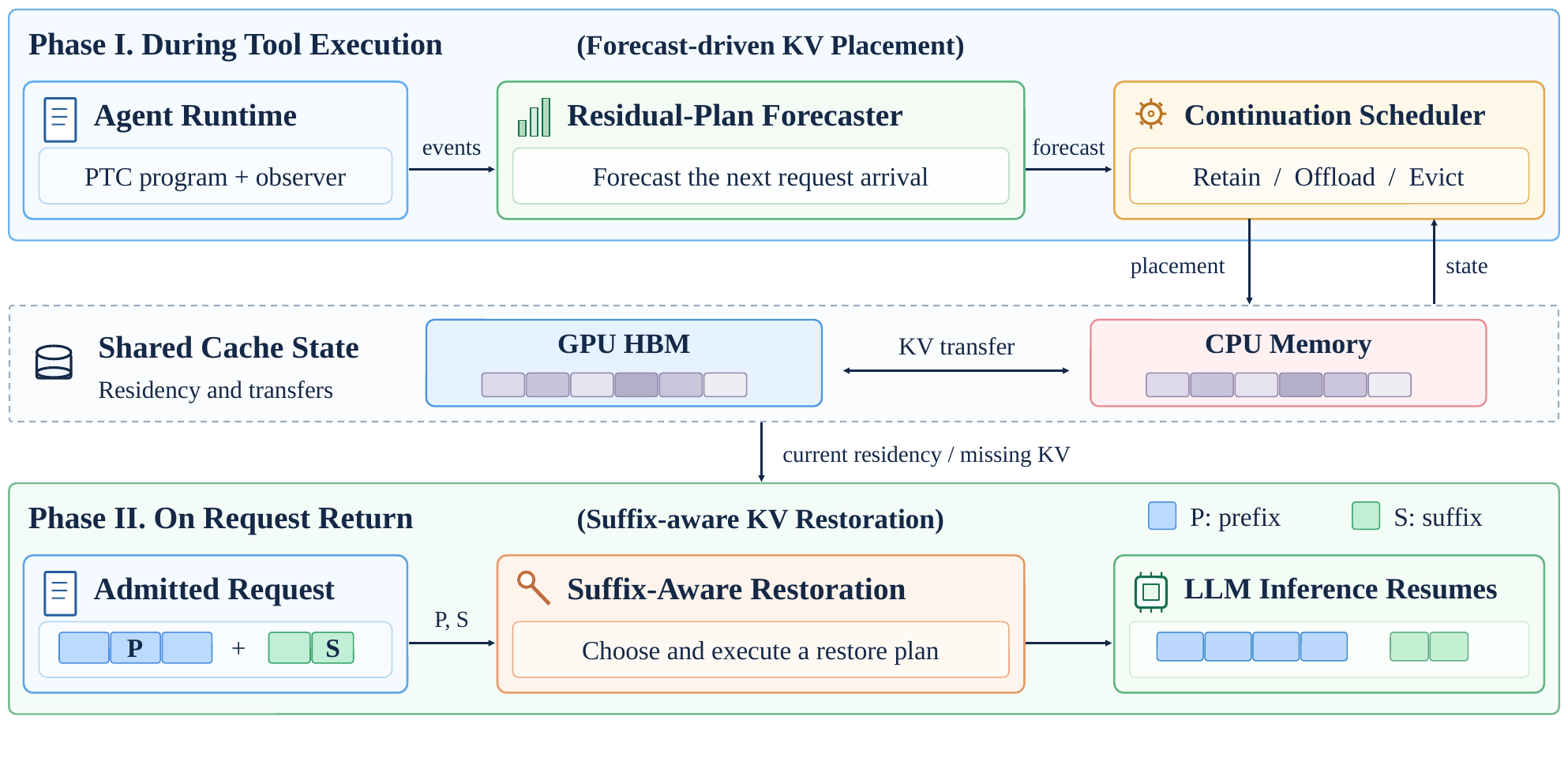}
\caption{ToolKV overview. Residual-program forecasts guide cache placement;
the returning prompt and shared cache state guide suffix-aware restoration.}
\label{fig:architecture}
\end{figure*}

\begin{figure}[!t]
\centering
\includegraphics[width=\linewidth]{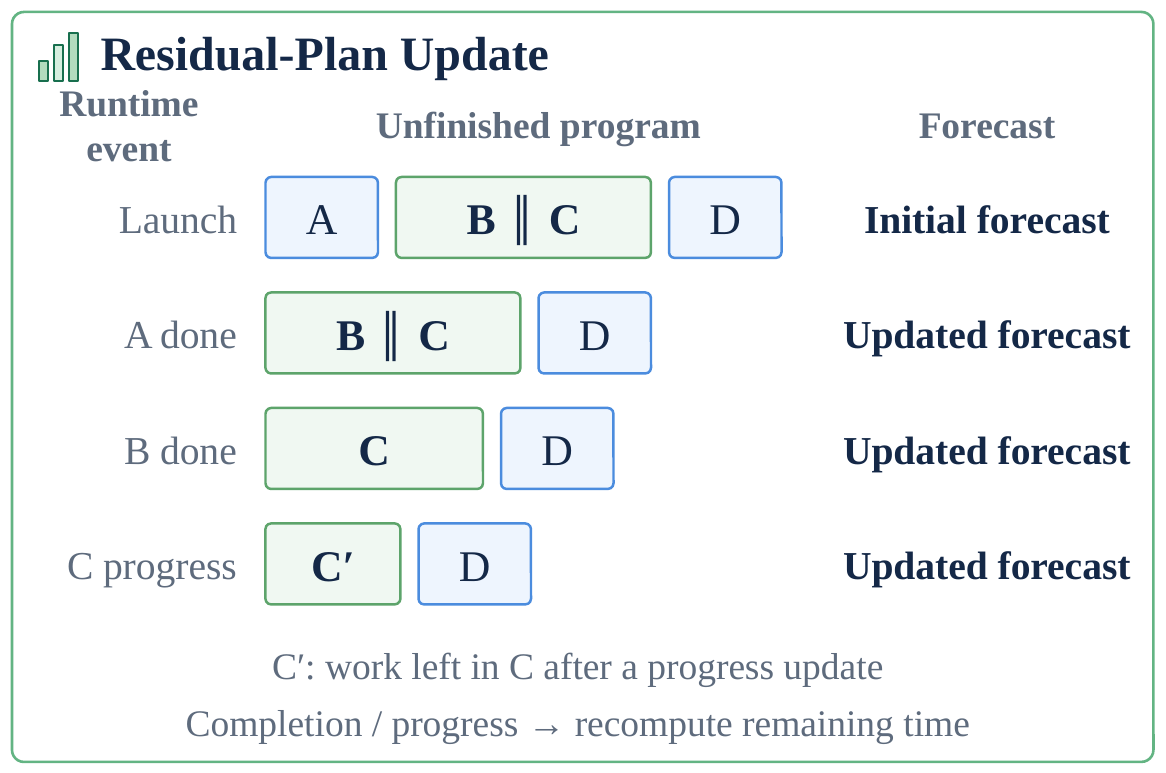}
\caption{Residual-plan updates for tool operations $A$--$D$: $A$ precedes
parallel $B,C$, followed by $D$. Completions remove operations; $C'$ denotes
unfinished $C$ after a progress update.}
\label{fig:residual-program}
\end{figure}
\section{System Overview}
\label{sec:overview}

ToolKV connects a residual-plan forecaster, a continuation scheduler,
and SplitReload (Figure~\ref{fig:architecture}). Runtime events update
when the next request is expected; observed prompt content bounds its
suffix. These signals drive placement and the two restoration phases.

The scheduler ranks retain, offload, and eviction plans using recovery,
migration, and queueing costs. The executor admits actions against current
CPU/HBM capacity and committed work. For CPU-resident KV eligible for
prefetch, SplitReload combines the return forecast with calibrated copy
and prefill costs to choose a Bulk amount and a just-in-time start.
Program updates revise this plan until the transfer is committed.

After tool return, the request adopts completed prefetched coverage and
streams the remaining KV during suffix prefill. Both phases read the
same CPU representation. When recovery starts at request arrival, the
same transfer mechanism places Bulk before forward execution and overlaps
Layerwise loading with computation. The forecaster, placement policy,
and restoration planner are detailed in Sections~\ref{sec:plancast}--\ref{sec:splitreload}.

\section{Forecasting the Next Request from the Residual Program}
\label{sec:plancast}

\Plancast{} is a PTC component that can be integrated independently into an
existing serving system. It consumes a supported program, historical tool
durations, and causally delivered execution events, and supplies continuation
timing estimates with validity information. A consumer-specific adapter maps
these estimates to the host cache policy; the host retains responsibility for
KV placement and data movement. We integrate the component with both ToolKV
and a TokenCake-based cache consumer. Section~\ref{sec:eval-plancast}
evaluates an information-source control within ToolKV and the component's
addition to TokenCake.

\subsection{Residual Execution Record}
\Plancast{} maintains the unfinished nodes, dependencies, active ages, and
worker state of the execution plan. Tool starts, completions, and progress
events update this record as the program runs.

\subsection{Recomposing the Live Program Frontier}
On each semantic event, \plancast{} rebuilds the residual composition and emits a
revised arrival distribution. Figure~\ref{fig:residual-program} illustrates
this update for the program
\begin{equation}
  A\rightarrow(B\parallel C)\rightarrow D.
  \label{eq:example-plan}
\end{equation}
After $A$ completes, the residual is
\begin{equation}
  R_t=\max(X_{B,t},X_{C,t})+X_D+X_{\mathrm{assembly}}.
  \label{eq:composition}
\end{equation}
After $B$ completes its term disappears. Calls in parallel branches may still
share workers and serialize, so the forecaster composes duration samples
through the dependency and resource constraints instead of adding marginal
quantiles. Historical timing samples supply node durations; the residual
graph determines how they combine. Algorithm~\ref{alg:plancast} shows how
each event updates the graph and its predicted completion time.

\begin{algorithm}[t]
\small
\caption{Forecasting from the residual program}
\label{alg:plancast}
\begin{algorithmic}[1]
\REQUIRE execution graph $G$, new event $e$, current time $t$
\ENSURE remaining-time distribution $F_t$
\STATE $G_t\gets$ update $G$ with the observed event $e$
\STATE remove finished nodes and satisfy their dependencies
\STATE update active nodes' remaining times from elapsed execution
\STATE \textbf{if} the remaining graph is unknown, \textbf{return} unavailable
\STATE propagate completion times through $G_t$:
\STATE \quad sequential work: add durations along the path
\STATE \quad parallel work: take the latest completion at each join
\STATE \quad shared workers: defer work until resources are available
\STATE $F_t\gets$ distribution of graph completion plus result assembly
\STATE \textbf{return} $F_t$
\end{algorithmic}
\end{algorithm}

\subsection{Return Uncertainty and Suffix Bounds}
The graph yields a distribution of return times. Its quantiles express
uncertainty, and its probability mass within a time horizon indicates
near-term continuation demand. A later distribution makes HBM release
more attractive. At each semantic event,
the scheduler can evaluate the same physical actions against the revised
arrival scenarios. A validity indicator records which dependency and progress
observations contributed to the forecast and guides the standard fallback
for unsupported regions.

The suffix becomes observable before the parent PTC program finishes.
Let $S$ be the number of tokens following the reusable cached prefix in
the next request. This includes tool-call text without reusable KV, the
selected tool output, and prompt-formatting tokens. At time $t$, the
renderer identifies the portion already fixed for that request: the
known uncached tail and subtool results committed by the program's
output-selection logic. Its token count gives
\begin{equation}
  \underline S_t \le S.
  \label{eq:suffix-bound}
\end{equation}
The bound is measured on the stable rendered token sequence, so it grows
as the program commits more prompt content. For example, a selected
result from $B$ can contribute while parallel subtool $C$ is still running
in Figure~\ref{fig:residual-program}. Filtering and aggregation determine
which output becomes part of this sequence.

The bound quantifies available suffix-prefill computation before all output is known.
An estimate of the remaining selected output augments it to form
$\hat S_t\ge\underline S_t$. Calibrated prefill costs map the known
suffix to a transfer-overlap window and the estimate to a predicted completion
cost. At arrival, the rendered prompt supplies the actual $S$ for
foreground restoration.

\section{Continuation-Aware Scheduling: From Forecast to Action}
\label{sec:scheduler}

\subsection{Physical Feasibility Gates Placement}
The controller separates a job's desired placement from its physical
availability. It tracks ownership and outstanding copies for each reusable
prefix, reserves capacity before a transfer, makes restored coverage visible
only after all ranks acknowledge completion, and frees source state only
after the final reference disappears. 

Placement decisions use whole-owner granularity.
ToolKV can release a CPU duplicate, demote an HBM copy, discard cached
coverage, or build a complete CPU backup. Discard incurs recomputation.
Active, prepared, and in-flight owners never enter the victim set. The
owner-level unit lets the controller validate transitions with shared references.

\subsection{Compare Executable Placement Plans}
\label{sec:forecast-actions}
Planning is demand driven. When an arrived request lacks completion space,
the controller constructs alternative placement plans for that request. A
plan is feasible only if every step fits within the available GPU and CPU
KV-cache space and the sequence supplies the required foreground space.

Let $\mathcal P_t$ be the bounded set of feasible plans, and let $i$ index
owners changed by a plan. ToolKV chooses the plan that minimizes a cache-delay
surrogate:
\begin{equation}
\begin{aligned}
\widehat C(p)={}&C_{\mathrm{demand}}(p)\\
&+\sum_{i\in p}\left[\Delta R_i+B_i(M_i+A_i)+E_i\right],\\
p^*={}&\arg\min_{p\in\mathcal P_t}\widehat C(p).
\end{aligned}
\label{eq:decision}
\end{equation}
Here $\Delta R_i$ is the change in next-use recovery cost, $M_i+A_i$ is
migration and synchronization time, $B_i$ counts blocked READY requests
charged for that setup, and $E_i$ estimates their additional queue delay
when the displaced owner returns. Charging both displaced owners and queued
requests prevents a locally cheap eviction from hiding its system-wide cost.
Model computation is common to all candidate plans.

Arrival samples enter $E_i$, together with measured prefill, decode, restore,
and observed job-order costs. The objective includes the full next-use recovery cost of discarded
prefixes.

\subsection{Commit Cache Transitions Safely}
\begin{figure}[t]
\centering
\includegraphics[width=\linewidth]{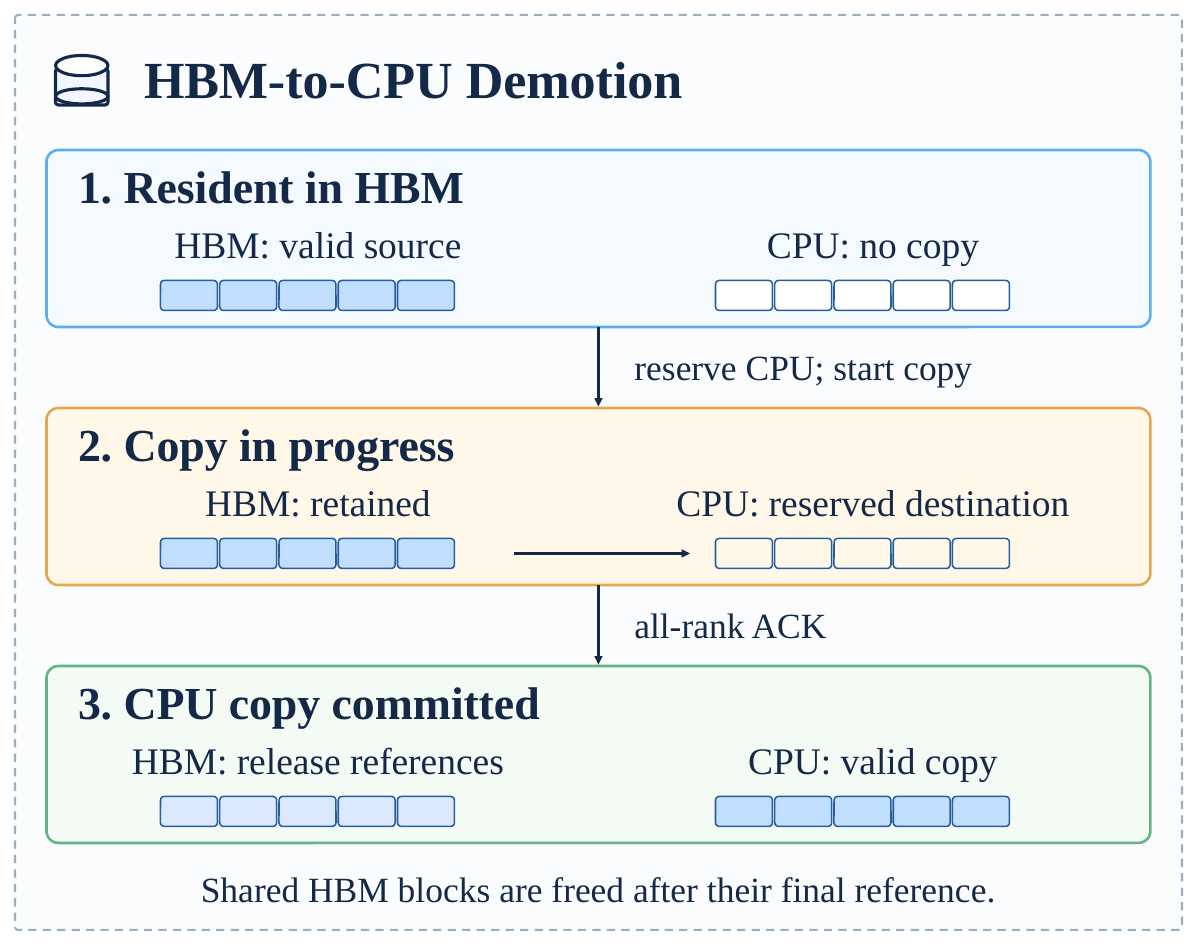}
\caption{HBM-to-CPU demotion reserves CPU space and retains the HBM source
until all ranks acknowledge completion. Shared blocks are freed only after
their final reference is released.}
\label{fig:cache-migration}
\end{figure}

Before a destructive transition, the executor revalidates the ownership and
capacity used for the decision. During demotion
(Figure~\ref{fig:cache-migration}), the HBM source remains valid until all
ranks acknowledge the copy; only then does the CPU copy become authoritative
and the source references are released. Returning requests reconcile the
actual prompt with physical coverage and restore or recompute the missing
interval. Active completion space and committed transfers remain protected.

\section{Two-Stage SplitReload}
\label{sec:splitreload}

\begin{figure}[t]
\centering
\includegraphics[width=\linewidth]{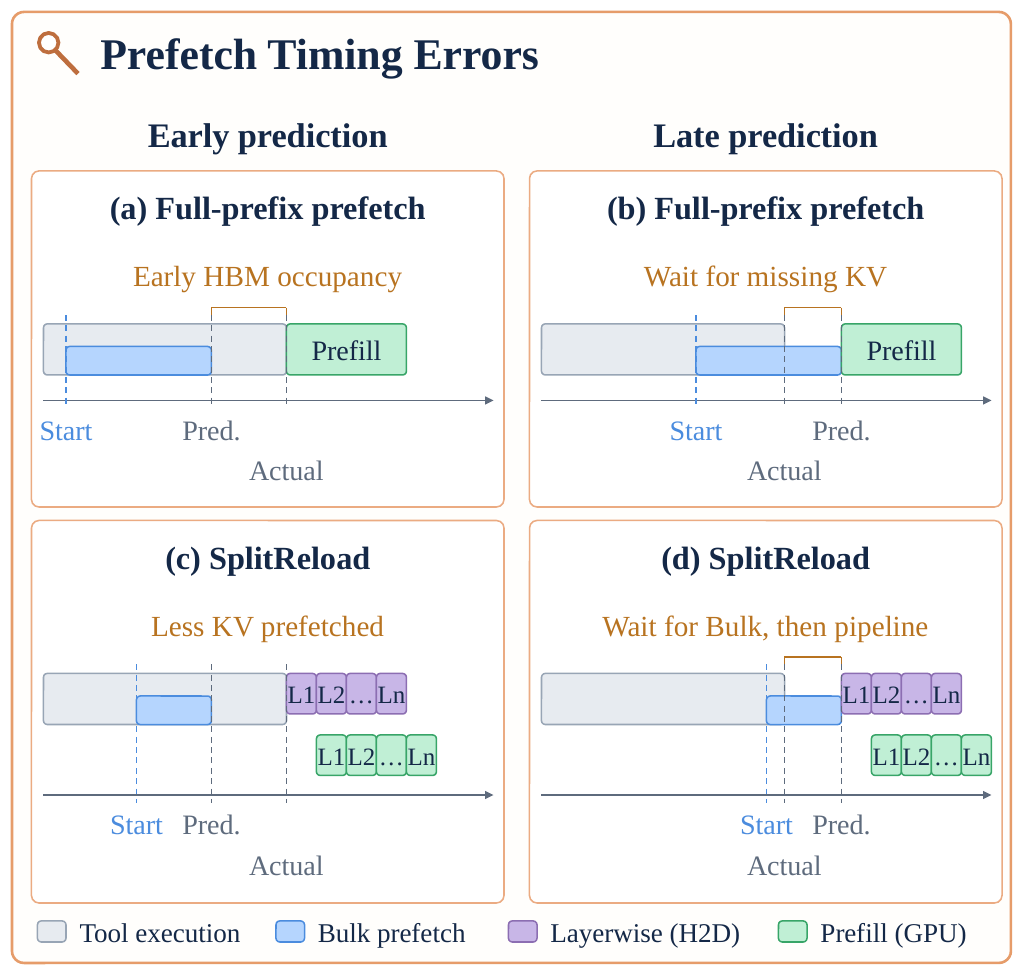}
\caption{Prefetch timing errors with full-prefix prefetch (a,b) and
SplitReload (c,d). Each column shares predicted and actual return times;
SplitReload starts its smaller Bulk prefetch later. Layerwise begins after
both tool return and Bulk completion.}
\label{fig:hybrid-restoration}
\end{figure}

Prefetch timing alone leaves two sources of inefficiency
(Figure~\ref{fig:hybrid-restoration}). If the predicted return is early,
prefetched KV occupies HBM before the agent can use it. If the prediction
is late, the agent returns before its KV is ready and waits for the
remaining transfer. Preparing the entire missing prefix amplifies both
the advance memory footprint and the transfer that must finish at return.

SplitReload uses the suffix's compute window to divide restoration across
the tool-return boundary. It schedules a partial Bulk prefetch during
tool execution and streams the remaining KV layer by layer during suffix
prefill. The return forecast determines when to start; the growing
suffix determines how much transfer can be deferred. Thus, PTC progress
informs both the timing and amount of prefetch.

\subsection{Choosing the Prefetch Amount}
Let $H$ be reusable tokens in HBM, $M$ CPU-backed tokens missing from
HBM, and $x\in[0,M]$ the tokens assigned to Layerwise loading. The Bulk
amount is $B=M-x$, and the Layerwise ratio is $r=x/M$ for $M>0$.

The suffix bound gives a lower bound on the ratio supported by the calibrated
overlap model. For a fixed prefix $P=H+M$ and execution configuration, let
$\underline C_\ell(P,\underline S_t)$ be a conservative compute window
from the calibrated profile: a lower envelope over supported suffix lengths
$s\ge\underline S_t$. With $R_\ell(x)$ denoting a layer's reload time,
the corresponding ratio is
\begin{equation}
\underline r_t=\max\left\{\frac{x}{M}:\begin{array}{l}
  0\le x\le M,\\
  R_\ell(x)\le\underline C_\ell(P,\underline S_t),\\
  \ell=2,\ldots,n
\end{array}\right\}.
\label{eq:ratio-bound}
\end{equation}
Here the window for layer $\ell$ comes from the preceding layer's
computation. As $\underline S_t$ grows, the lower envelope and the
overlap-supported ratio can increase. This identifies a portion of KV
that can remain on CPU for pipelined restoration. The first-layer startup
and transfer interference enter the full latency model used to select
the final split.

Let $L$ denote the available time between the start of prefetch and the
predicted return. The estimated post-return latency is
\begin{equation}
\begin{aligned}
\widehat T(x;L)={}&T_{\mathrm{prefill}}(H+M,\hat S_t)\\
 &+\pos{D_{\mathrm{bulk}}(M-x)-L}\\
 &+T_{\mathrm{start}}(x)+\widehat W(x;H+M,\hat S_t),
\end{aligned}
\label{eq:split}
\end{equation}
where $D_{\mathrm{bulk}}$ includes transfer initiation and copying.
The exposed Layerwise cost is
\begin{equation}
\widehat W(x;P,S)=\sum_{\ell=2}^{n}\pos{R_\ell(x)-C_\ell(P,S)}
                    +I(P,S,x).
\label{eq:layerwise-stall}
\end{equation}
Here $C_\ell$ is the compute overlap window, and $I$ is the calibrated
interference cost. The positive parts capture transfers exposed after tool execution and
per-layer computation. All timing terms are fitted from measurements on
the target device for the model and execution configuration.

Layerwise reduces advance HBM occupancy but adds staging and initiation
costs. Among feasible chunk-aligned splits, the planner minimizes predicted
latency, then selects the smallest Bulk amount within a tolerance
$\delta$ of that minimum:
\begin{equation}
 x^*=\max\{x:\widehat T(x;L)\leq \widehat T_{\min}(L)+\delta\}.
\label{eq:prefetch-size}
\end{equation}
The tolerance uses calibration uncertainty and a bounded HBM-pressure
allowance. KV-cache capacity and limits on background copying constrain
feasible splits.

\subsection{Timing Bulk Prefetch from PTC Progress}
Let $\hat R_t$ be a chosen quantile of the forecaster's remaining-time
distribution at time $t$. With a scheduling margin $\epsilon$, the
planner schedules the selected Bulk amount at
\begin{equation}
 t_s=t+\max\{0,\hat R_t-D_{\mathrm{bulk}}(B)-\epsilon\}.
\label{eq:prefetch-start}
\end{equation}
PTC updates revise the uncommitted plan. On admission, the split is fixed
and destination capacity is reserved, preserving foreground completion
space. Generation-bound callbacks retire superseded timers.

\subsection{Layerwise Completion and Foreground Recovery}
Both phases read the same CPU objects. Bulk transfers its interval
before computation; Layerwise streams the remainder on a load stream.
Each attention layer waits for its own KV while subsequent layers load.

At arrival, the executor matches the prompt to completed coverage and
reconciles outstanding transfers; all-rank completion makes KV reusable. If restoration begins at arrival,
$L=0$ and the actual suffix replaces $\hat S_t$ in the cost model. The
foreground selector compares Bulk, Layerwise, and interior splits,
accepting an interior split when its predicted gain over the faster
endpoint exceeds the calibration-error guard. Bulk then executes before
forward computation, followed by Layerwise transfer during suffix prefill.

\section{Implementation}
\label{sec:implementation}
ToolKV integrates a program observer, a continuation-aware controller, and
a SplitReload executor with vLLM and LMCache \cite{vllm,lmcache}.

\paragraph{Program observation and forecasting.}
The observer associates a validated call plan with each PTC invocation and
matches runtime events to its call sites. Events carry invocation identities
so that delayed progress cannot update a subsequent tool window. A side
channel delivers starts, completions, and progress to the forecaster while
tool execution and request submission proceed independently. The forecaster
exposes return-time samples and validity information through an adapter used
by both ToolKV and the TokenCake integration.

\paragraph{Scheduler integration.}
The controller runs at semantic events and bounded timer ticks. It coalesces
progress events and evaluates placement candidates against the current
cache state and serving queue. The JIT coordinator turns the planned Bulk
amount and predicted return into a transfer timer, revising it until admission.
Callbacks carry plan generations so superseded timers cannot launch stale
transfers.

\paragraph{Restoration execution.}
Bulk and Layerwise read the same bulk-format objects in LMCache's LocalCPU
store. The Layerwise worker stages K/V planes on a load stream; each
attention layer synchronizes with its corresponding completed transfer.
At request arrival, the executor reconciles completed prefetch coverage
and outstanding copies before restoring the missing interval. This keeps
the scheduler's restoration plan connected to the coverage actually
available to model execution.

\input{sections/evaluation}

\section{Related Work}
\label{sec:related}

\paragraph{Agent state and cache scheduling.}
InferCept manages interrupted augmented-model inference \cite{infercept}.
Continuum combines reuse estimates, reload/recompute cost, and queueing in
its TTL and program scheduling policy \cite{continuum}. CacheWise studies coding-agent
workloads \cite{cachewise}, TokenCake coordinates multi-agent KV resources
\cite{tokencake}, KVFlow uses an agent-step graph \cite{kvflow}, and
CacheScout learns execution transitions \cite{cachescout}. ToolKV focuses on
the residual structure within a running PTC invocation and on making the
resulting cache plan executable under physical memory constraints.

\paragraph{Programmable execution.}
SGLang exposes structured language-model programs and prefix reuse
\cite{sglang}; programmable Pie exposes application-level inference and KV
management through inferlets \cite{pie_programmable}. These works provide
complementary ways to expose application semantics to serving. ToolKV uses
the evolving PTC program to forecast the next model request and exposes
these forecasts as a reusable component for cache management. Its integrated
system combines this information with physical placement and suffix-aware
restoration.

\paragraph{Storage and transfer overlap.}
CachedAttention, LMCache, and the CPU-pooling Pie system support hierarchical
KV management and overlap of transfer with computation
\cite{cachedattention,lmcache,pie_memory}; Strata studies hierarchical context
caching \cite{strata}. ToolKV builds on this substrate. Its restoration
choice uses the resident and missing prefix together with suffix computation
to choose an endpoint or interior split from one CPU representation. 

\section{Conclusion}
\label{sec:conclusion}

\sys{} turns residual-program structure and suffix computation into
coordinated KV placement and two-stage restoration. Across the evaluated
arrival rates, it reduces model-serving time and full-task completion
time. Its PTC forecaster also improves TokenCake through the
existing cache-policy interface, and fixed-residency controls show the
benefits of adaptive splitting and transfer--compute overlap.

\section*{AI Usage Disclosure}
OpenAI Codex assisted with writing portions of the implementation and
figure-generation code, manuscript editing, literature and venue-rule
lookup, review of experimental artifacts, LaTeX formatting corrections,
and proposals for additional experiments. DeepSeek and DeepSeek Harness
assisted with collecting agent execution traces.

\clearpage
\begingroup
\urlstyle{same}
\renewcommand{\bibfont}{\normalsize\raggedright}
\bibliographystyle{unsrtnat}
\bibliography{references}
\endgroup

\end{document}

%% file: sections/evaluation.tex
\section{Evaluation}
\label{sec:evaluation}

We first compare complete-system performance across offered loads, then
isolate the contributions of PTC forecasting and SplitReload. The PTC study
also tests whether the forecaster improves an existing cache manager through
its integration with TokenCake.

\subsection{Experimental Methodology}
\label{sec:eval-setup}

\paragraph{Testbed and baselines.}
We use Qwen3-32B on an H200 NVL GPU with approximately 140\,GiB of
GPU memory, BF16, and eager execution. The CPU KV cache has a capacity
of 32\,GiB.
The scheduling limit is 2,048 tokens, and the maximum context is 40,960 tokens.

We compare vLLM, the official Continuum preview implementation, TokenCake,
and ToolKV. vLLM and Continuum use Bulk restoration; TokenCake uses its
native offloading path and outer-history predictor; ToolKV uses its unified
placement policy.

\paragraph{Workloads.}
The main workload comprises 24 multiturn tasks with 120 PTC invocations.
The programs combine shell commands and file access in varied multistage
sequences, mixing short operations with long tool waits. They differ in
the number, order, and composition of subtool calls, exposing different
residual programs as execution progresses. Tool-call durations vary within
and across tasks, reflecting the heterogeneous tool latencies observed in
our agent traces. Together with growing contexts across turns, this
variation exercises cache reuse under changing continuation times and KV
footprints.

All policies replay the same tool programs, timings, and token sequences.
We vary only the initial arrival rate across four loads spanning
0.0167--0.5 jobs/s. Initial contexts contain approximately 20K--35K tokens.
Two additional workloads evaluate PTC in TokenCake: a 120-window
confirmation set and a seven-task retention-policy ablation.

\paragraph{Metrics.}
We report mean full-task JCT, from initial arrival to final response, and
\emph{model-serving time}, the sum of a task's model-request latencies,
including queueing. JCT additionally includes tool execution and transitions
between requests. Resume TTFT measures continuation latency. Prefix cache hit rate is the
fraction of continuation-prefix tokens reused from GPU or CPU, excluding
new suffix tokens and initial cold requests from the denominator.
Recomputed tokens count cached-prefix positions evaluated again;
transfer totals count completed KV copies.

\subsection{End-to-End Performance}
\label{sec:eval-system}

\begin{figure}[t]
\centering
\includegraphics[width=\columnwidth]{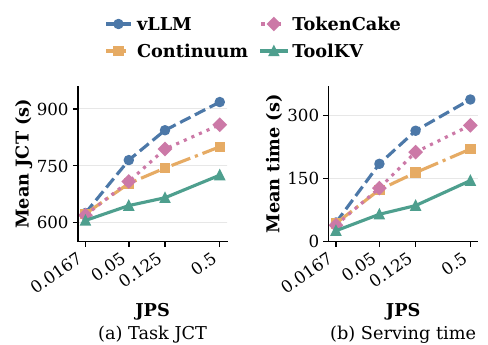}
\caption{Mean task completion and model-serving time across four arrival
rates (24 tasks).}
\label{fig:load-curve}
\end{figure}

ToolKV achieves the lowest mean JCT at every measured load, improving
over Continuum by 2.84--10.54\% (Figure~\ref{fig:load-curve}). Its
model-serving time falls by 34.06--47.87\%. At 0.5 jobs/s, lower engine
queueing accounts for 66.40\,s of the 75.01\,s model-serving-time improvement.

\paragraph{Cache reuse and continuation latency.}
\label{sec:eval-work}

\begin{figure}[t]
\centering
\includegraphics[width=\columnwidth]{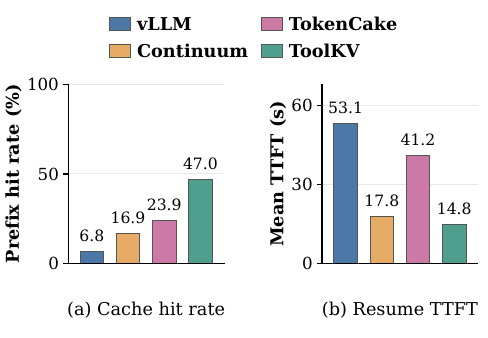}
\caption{Prefix cache hit rate and mean resume TTFT at 0.5 jobs/s (24 tasks).}
\label{fig:service-work}
\end{figure}

ToolKV's higher prefix cache hit rate accompanies lower resume TTFT
(Figure~\ref{fig:service-work}), as cached prefixes avoid repeated computation.
At the same load, ToolKV performs more H2D restoration but
substantially less D2H transfer than Continuum, indicating more effective
reuse of CPU-resident state.

\input{sections/window_variance}

\subsection{Contribution of PTC Forecasting}
\label{sec:eval-plancast}

We evaluate the PTC forecaster in two cache consumers: ToolKV and
TokenCake. Within each comparison, we change the forecast source while
holding the cache policy, resources, and queue-order rules fixed.
The ToolKV control isolates the information used by our scheduler; the
TokenCake control tests the same component through an existing system's
cache-policy interface.

\input{sections/ptc_integrated_table}
\input{sections/ptc_integrated}

\begin{figure}[t]
\centering
\includegraphics[width=\linewidth]{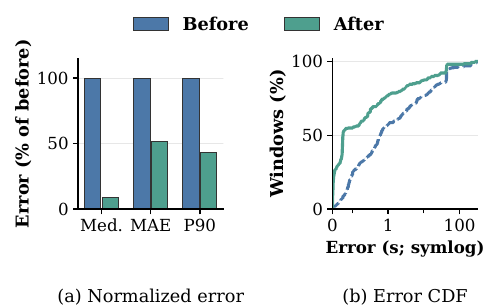}
\caption{Arrival-prediction errors before and after the first subtool result
(304 paired windows). In (a), each metric is normalized to Before = 100\%.}
\label{fig:ptc-update-timing}
\end{figure}

\paragraph{Prediction updates.}
We also measure how the forecast changes within a tool window.
Arrival-prediction error falls after the first subtool result
(Figure~\ref{fig:ptc-update-timing}, 304 paired windows from 43 tasks).
The forecaster recomposes the unfinished program as subtool results arrive,
providing updated return estimates to the cache policy.

\paragraph{Integrating PTC into TokenCake.}
We replace TokenCake's training-median plus EWMA outer-history predictor
with the PTC forecaster, retaining its CPU retention policy and native
HBM ordering. An adapter supplies updated return estimates through
TokenCake's existing policy interface.
Each of the 120 confirmation windows forms a
\emph{window job}: a cold request, tool interval, and continuation.
These jobs share a queue with arrivals every 8\,s. The configuration is
selected on development windows and evaluated on the separate confirmation set.

\begin{table}[H]
\centering
\small
\caption{TokenCake with outer-history and PTC forecasters on the
120-window confirmation set, with a 192\,GiB CPU KV cache.}
\label{tab:plancast-confirmation}
\setlength{\tabcolsep}{4pt}
\begin{tabular}{@{}lrr@{}}
\toprule
Metric & \shortstack{TokenCake\\Outer-history} &
\shortstack{TokenCake\\PTC forecaster} \\
\midrule
Mean window-job JCT (s) & 250.48 & 219.72 \\
Makespan (s) & 1,382.48 & 1,364.65 \\
Prefix cache hit rate (\%) & 60.8 & 70.8 \\
\bottomrule
\end{tabular}
\end{table}

PTC lowers mean window-job JCT by 12.28\%
(Table~\ref{tab:plancast-confirmation}). Updated return forecasts improve
CPU save/protection timing and prefix reuse through TokenCake's existing
cache-policy interface.

\paragraph{Retention-horizon and policy controls.}
These controls distinguish updated return forecasts from simply retaining
CPU state for longer. We compare runtime PTC with fixed retention horizons
using seven queued two-turn tasks, one with a long tool wait and six with
shorter waits. The training-max baseline
predicts return using the longest outer-call duration in the training
history; the doubled-horizon control uses twice that value. Both guide the
same CPU retention policy. Table~\ref{tab:ptc-controls}
also includes reversed execution order and a new seed.

\begin{table}[H]
\centering
\small
\caption{TokenCake retention-policy ablations: mean JCT (s) for seven
queued tasks per configuration.}
\label{tab:ptc-controls}
\begin{tabular}{@{}lrr@{}}
\toprule
Control block & Baseline & Runtime PTC \\
\midrule
Training-max, reverse order & 32.272 & 27.513 \\
Training-max $\times 2$ & 32.298 & 27.543 \\
Training-max, new seed & 31.997 & 29.483 \\
Until-resume, once vs. runtime & 32.185 & 32.226 \\
\bottomrule
\end{tabular}
\end{table}

The benefit persists against longer fixed horizons. In the until-resume
control, both one-shot and runtime forecasts protect CPU state until the
continuation arrives, making retention independent of forecast updates.
Their similar JCT connects the benefit of runtime updates to the cache
decisions that those updates change.

\begin{figure}[t]
\centering
\includegraphics[width=\columnwidth]{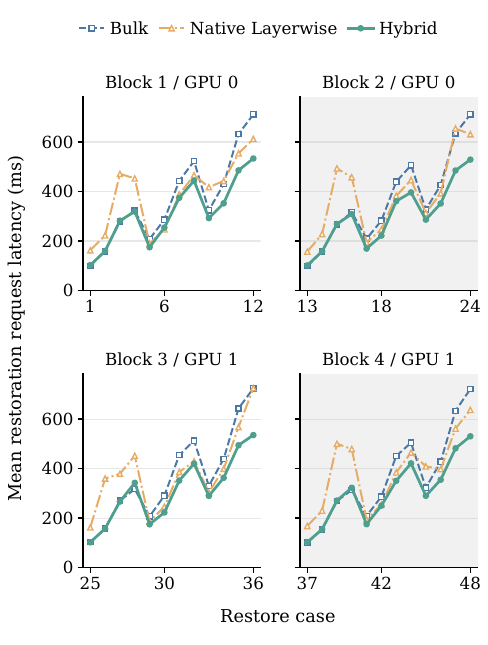}
\caption{Restoration request latency across 48 block--shape cases.
Each point averages five requests; cases are ordered by $S$, then $P$.}
\label{fig:restore-threeway}
\end{figure}

\subsection{Contribution of SplitReload}
\label{sec:eval-reload}

We compare three restoration paths with identical CPU-resident prefixes
and input tokens. Bulk uses LMCache's native whole-prefix loading;
Native Layerwise uses its per-layer storage and loading; Hybrid uses
bulk-format CPU objects and selects the split online.

Using the testbed settings, we evaluate all 12 combinations of
$P\in\{8192,16384,32768,38912\}$ and $S\in\{256,1024,1792\}$
in four independent server blocks, two per H200 GPU. Each request restores
the full CPU prefix with GPU prefix caching disabled. We measure
client-observed latency for one-token requests; each point averages five
requests after one warmup.

Hybrid adapts the transfer split to the suffix compute window
(Figure~\ref{fig:restore-threeway}). It favors Bulk at $S=256$ and exploits
Layerwise overlap at the two longer suffixes, lowering mean latency by
11.16--25.80\% relative to Bulk. Hybrid also improves over Native
Layerwise in all 12 shape averages.

\input{sections/reload_independent}

%% file: sections/window_variance.tex
\begin{figure}[t]
\centering
\includegraphics[width=\columnwidth]{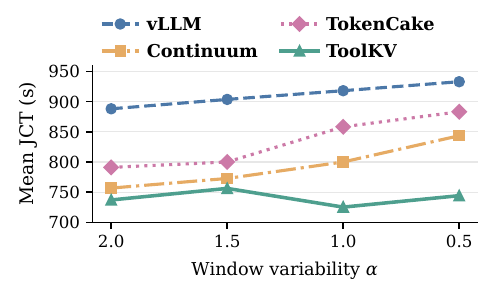}
\caption{Mean task JCT across tool-window variability at 0.5 jobs/s.}
\label{fig:window-variance-jct}
\end{figure}

\paragraph{Tool-window variability.}
At 0.5 jobs/s, we raise each task's tool-window durations to the power
$\alpha$ and renormalize them to preserve its total tool-execution time.
Larger $\alpha$ increases within-task variability. Figure~\ref{fig:window-variance-jct} shows that
ToolKV achieves the lowest mean JCT at all four variability levels,
ranging from 725 to 756\,s. It reduces mean JCT by 2.1--11.8\% relative to
Continuum, the strongest baseline across these settings.

%% file: sections/ptc_integrated_table.tex
\begin{figure}[t]
\centering
\includegraphics[width=\columnwidth]{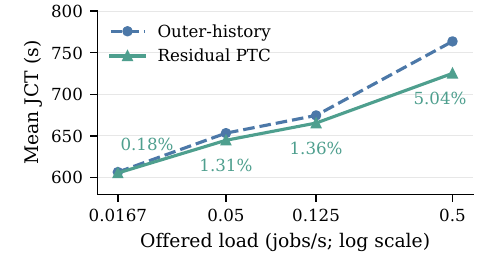}
\caption{Forecasting ablation with fixed placement and Hybrid restoration
(24 tasks per load). Labels show JCT reductions relative to Outer-history.}
\label{fig:ptc-integrated}
\end{figure}

%% file: sections/ptc_integrated.tex
\paragraph{Effect within ToolKV.}
Outer-history uses historical outer-call durations and elapsed time;
Residual PTC adds subtool events and the remaining program. Both use the
same 24-task inputs at each load. Each forecast feeds the same placement
search and restoration planner, so the controller has the same available
actions in both arms. The JCT benefit grows with offered load,
reaching 5.04\% at 0.5 jobs/s (Figure~\ref{fig:ptc-integrated}).

%% file: sections/reload_independent.tex
\paragraph{Split selection and pipelining.}
To separate the two contributions, we compare Bulk, Layerwise, and online selection through the
same Hybrid implementation across 16 shapes, including four excluded
from fitting. At the three shapes where the selector chooses an interior
split, latency improves by up to 14.1\% over the faster endpoint.
A same-copy serial control holds the split and bytes fixed; pipelining
reduces latency by 32.0\% at 64K/1K. Results average four block medians.